\documentclass{iopjournal}
\usepackage[utf8]{inputenc}
\usepackage{graphicx}
\usepackage{tabularx}
\usepackage{amsmath,amssymb}
\usepackage{textcomp}
\hypersetup{hidelinks,breaklinks=true,
  pdftitle={A Deuterium-Helium-3 Tandem-Mirror Generator with Direct Energy Conversion: Closure and Named Extrapolations},
  pdfauthor={P. I. Ford; G. L. Kulcinski},
  pdfsubject={Design study of a D-3He tandem-mirror generator closing on measured component efficiencies},
  pdfkeywords={tandem mirror; deuterium helium-3; direct energy conversion; synchrotron; thermal barrier; REBCO; low-neutron fusion}}
\graphicspath{{figures/}}
\providecommand{\doi}[1]{\href{https://doi.org/#1}{doi:#1}}
\DeclareUnicodeCharacter{2605}{\ensuremath{\star}}
\DeclareUnicodeCharacter{2713}{\ensuremath{\checkmark}}
\DeclareUnicodeCharacter{2248}{\ensuremath{\approx}}
\DeclareUnicodeCharacter{2192}{\ensuremath{\rightarrow}}
\DeclareUnicodeCharacter{00D7}{\ensuremath{\times}}
\DeclareUnicodeCharacter{2264}{\ensuremath{\leq}}
\DeclareUnicodeCharacter{2265}{\ensuremath{\geq}}
\DeclareUnicodeCharacter{221A}{\ensuremath{\surd}}
\DeclareUnicodeCharacter{03B2}{\ensuremath{\beta}}
\DeclareUnicodeCharacter{03B7}{\ensuremath{\eta}}
\DeclareUnicodeCharacter{00B0}{\textdegree}
\providecommand{\br}{\hline}
\providecommand{\mr}{\hline}

\begin{document}
\articletype{Paper}
\title{A Deuterium--Helium-3 Tandem-Mirror Generator with Direct Energy Conversion: Closure and Named Extrapolations}
\author{P I Ford$^{1}$, G L Kulcinski$^{1}$, R J Weggel$^{1}$ and C Weggel$^{1}$}
\affil{$^{1}$Kronos Fusion Energy, Los Angeles, California 90071, USA \\ ORCID (P I Ford): 0000-0003-0395-1752 \\ \emph{G L Kulcinski, R J Weggel and C Weggel, co-founders.}}
\email{p.ford@kronosfusionenergy.com}

\begin{abstract}
We present a design study of a deuterium--helium-3 tandem-mirror generator in a 440\,m and a 1400\,m
configuration --- that closes on \emph{measured} component efficiencies, and we state explicitly the
extrapolations beyond demonstrated hardware on which that closure depends. The two configurations are the
same physics at different central-cell lengths. Using ions-only direct conversion at the best measured
ion-tube efficiency ($\eta_{\mathrm{ion}}=0.470$), the device closes with positive engineering gain on
measured efficiencies --- with no requirement-class \emph{efficiency} in the balance --- at the design
operating point ($x_{^3{\rm He}}=0.30$): $Q_E=1.31$ for a net electric output of $+850$ to
$+2832$\,MW$_{\mathrm{e}}$ across the 440--1400\,m configurations, \emph{provided} the end plug reaches the
required density ratio $n_p/n_c\approx16$. That plug density ($\sim\!4\times10^{21}$\,m$^{-3}$, roughly two
orders of magnitude above any operated tandem-mirror plug) is the design's single largest open requirement;
at the reference plug ratio the balance does not close ($Q_E=0.63$). Pure deuterium
does \emph{not} close at any plug ratio ($Q_E$ falls to $0.42$), and the reason is a charged-power budget
rather than confinement: at the design
operating point the charged power is a factor $\sim$5.8 short of the axial loss (697 versus 4055\,MW at 440\,m,
length-independent). The study's principal new
result concerns synchrotron reabsorption: the effective harmonic cutoff is not a fixed property of the
plasma but scales as the one-third power of the minor radius, $n^\ast\propto a^{1/3}$, so synchrotron loss is
a function of machine size rather than a fixed fraction of fusion power. Two extrapolations are named rather
than absorbed: the 26.49\,T plug throat \emph{field} is $0.82\times$ an existing
all-superconducting record and is \emph{not} an extrapolation, but the plug \emph{density} it must sustain
($n_p/n_c\approx16$, the closure requirement above) is; electron direct conversion at the relevant
energy is a requirement; and the thermal barrier --- attempted on a historical tandem mirror, which returned
a measured negative --- is the one real physics gate. The direct-conversion exhaust train assumed here is
anticipated in full by prior designs and is presented as an implementation of established architecture.
Economics are reported separately and are not a condition of the physics result.
\end{abstract}
\keywords{tandem mirror; deuterium helium-3; direct energy conversion; synchrotron harmonic cutoff; thermal barrier; REBCO high-field magnet; low-neutron fusion}

\clearpage
{\small\tableofcontents}
\newpage

\begin{center}\includegraphics[width=\linewidth]{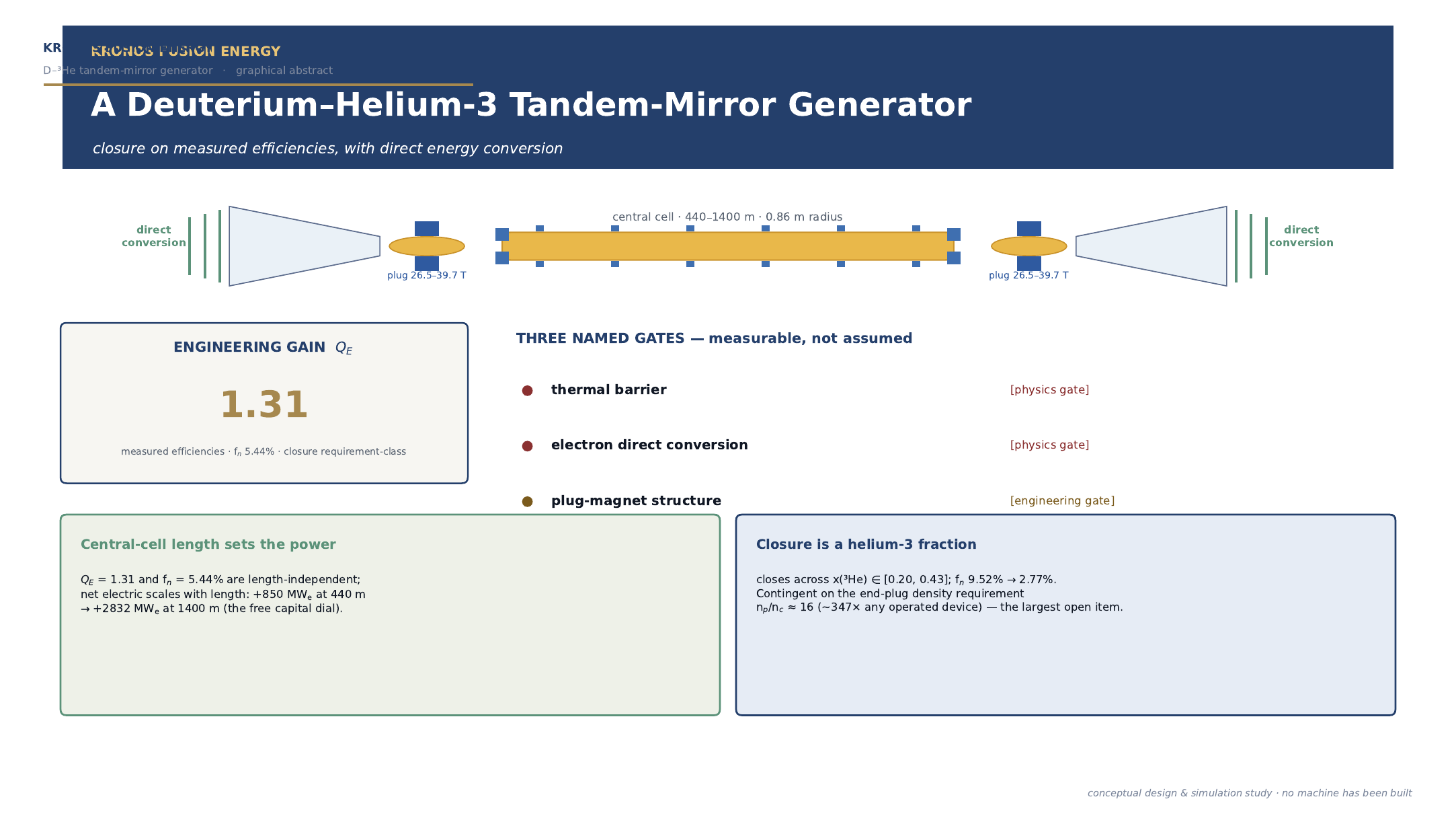}\end{center}
\noindent\textbf{Graphical abstract.} The Kronos D--\textsuperscript{3}He tandem-mirror generator (440\,m
to 1400\,m central cells): closure on measured component efficiencies at the design point
($Q_E=1.31$, net $+850$--$2832$\,MW$_{\mathrm{e}}$, contingent on the required $n_p/n_c\approx16$ plug density), a size-dependent synchrotron loss ($n^\ast\propto a^{1/3}$) the nearest prior treatment cannot reproduce, and
two named extrapolations plus one real physics gate --- the thermal barrier --- carried openly.
\par\vspace{6pt}

\section*{Nomenclature}
\addcontentsline{toc}{section}{Nomenclature}
\begin{table}[htbp]\centering\footnotesize
{\setlength{\tabcolsep}{3pt}\begin{tabularx}{\textwidth}{@{}l>{\raggedright\arraybackslash}X@{}}
\br
Symbol & Definition \\
\mr
$L_c$, $a$ & central-cell length (440\,m design point); plasma radius (0.86\,m) \\
$Q_E$ & engineering gain; 1.31 at the design point (net $+850$--$2832$\,MW$_{\mathrm{e}}$ over 440--1400\,m, at $n_p/n_c\approx16$); 0.63 at the reference plug ratio; pure D--D 0.42 \\
$\eta_{\mathrm{ion}}$, $\eta_{\mathrm{th}}$ & measured ion-tube DEC efficiency (0.470); electron/thermal recovery (0.45--0.50) \\
$n^\ast$ & synchrotron effective harmonic cutoff; $n^\ast\propto a^{1/3}$ \\
$B_{\mathrm{plug}}$ & plug throat field (26.49--39.74\,T; $0.82\times$ the 32.35\,T record) \\
$n_p/n_c$ & plug-to-central density ratio; $\approx16$ for closure (reference 10) --- the design's largest open requirement \\
$f_n$ & neutron power fraction; 5.44\% at the design point (low-neutron, not aneutronic) \\
\br
\end{tabularx}}
\end{table}

\clearpage
\section{Introduction}
A deuterium--helium-3 fusion generator is attractive for the same reason it is hard: most of its energy
emerges as charged particles that can, in principle, be converted to electricity directly, without a steam
cycle, at low neutron output. Capturing that advantage requires \emph{open} magnetic field lines --- a
mirror, not a tokamak --- so that the charged exhaust can be steered into a direct energy converter. The
tandem mirror with a high-field end plug is the natural configuration, and it has a long design lineage:
Ra~\cite{ra} (a D--$^3$He axisymmetric tandem mirror with Venetian-blind direct conversion), the ARTEMIS
D--$^3$He field-reversed-configuration plant of Momota \emph{et al.}~\cite{momota}, and the recent
high-field HTS mirror hardware demonstrated on WHAM~\cite{wham}.

This paper does not claim a new mirror concept. It does three things that a design study of this class
should do and rarely does. First, it \textbf{closes the power balance on \emph{measured} component
efficiencies} and reports the result with the model's own numerical-validity flag attached, rather than on
an aspirational converter efficiency (Section~\ref{sec:closure}). Second, it contributes one genuinely new
physics result --- that the \textbf{synchrotron effective harmonic cutoff scales with machine size},
$n^\ast\propto a^{1/3}$, so synchrotron loss is a design lever, not a fixed fraction of fusion power
(Section~\ref{sec:sync}). Third, it \textbf{names its extrapolations} rather than absorbing them into a
single optimum: two are retired to ``engineering, not physics,'' and exactly one --- the thermal barrier
--- remains a genuine physics gate with a measured historical negative (Section~\ref{sec:extrap}). Economics
are reported in a separate companion and are not a condition of any result here.

\section{Methods}
\label{sec:methods}
\textbf{Power balance.} The central-cell balance is evaluated with charged-particle, bremsstrahlung and
synchrotron channels; bremsstrahlung uses a relativistic form~\cite{svensson} with the exact
electron--electron coefficient $5(44-3\pi^2)/24\sqrt2=2.120022$, and synchrotron reabsorption is treated with an effective harmonic cutoff
(Section~\ref{sec:sync}) whose reabsorption model reproduces a published tokamak loss to within a factor of
order unity, in contrast to optically-thin forms that over-predict by three orders of magnitude at reactor
conditions. \textbf{Direct-conversion efficiencies} are taken from the measured tube record where one exists
and are otherwise flagged as requirements; the per-stage values and their sources are given in
Table~\ref{tab:dec}. \textbf{The plug field} is computed self-consistently from the Frank relation
$\phi_i=T_e\ln(n_p/n_c)$, which couples the plug drive power to the confining potential, at the density ratio
$n_p/n_c\approx16$ closure requires; the throat field is therefore reported as a pair (ion end, thermal end)
rather than a single number. \textbf{Closure} is reported at the design operating point
($x_{^3{\rm He}}=0.30$; $Q_E$ exceeds unity across $x_{^3{\rm He}}\in[0.20,0.43]$ at the required plug
ratio); the operating point passes the solver's own near-ignition guard (\texttt{near\_ignition = False}).

\section{Shared general results}
\begin{figure}[htbp]\centering
\includegraphics[width=0.62\linewidth]{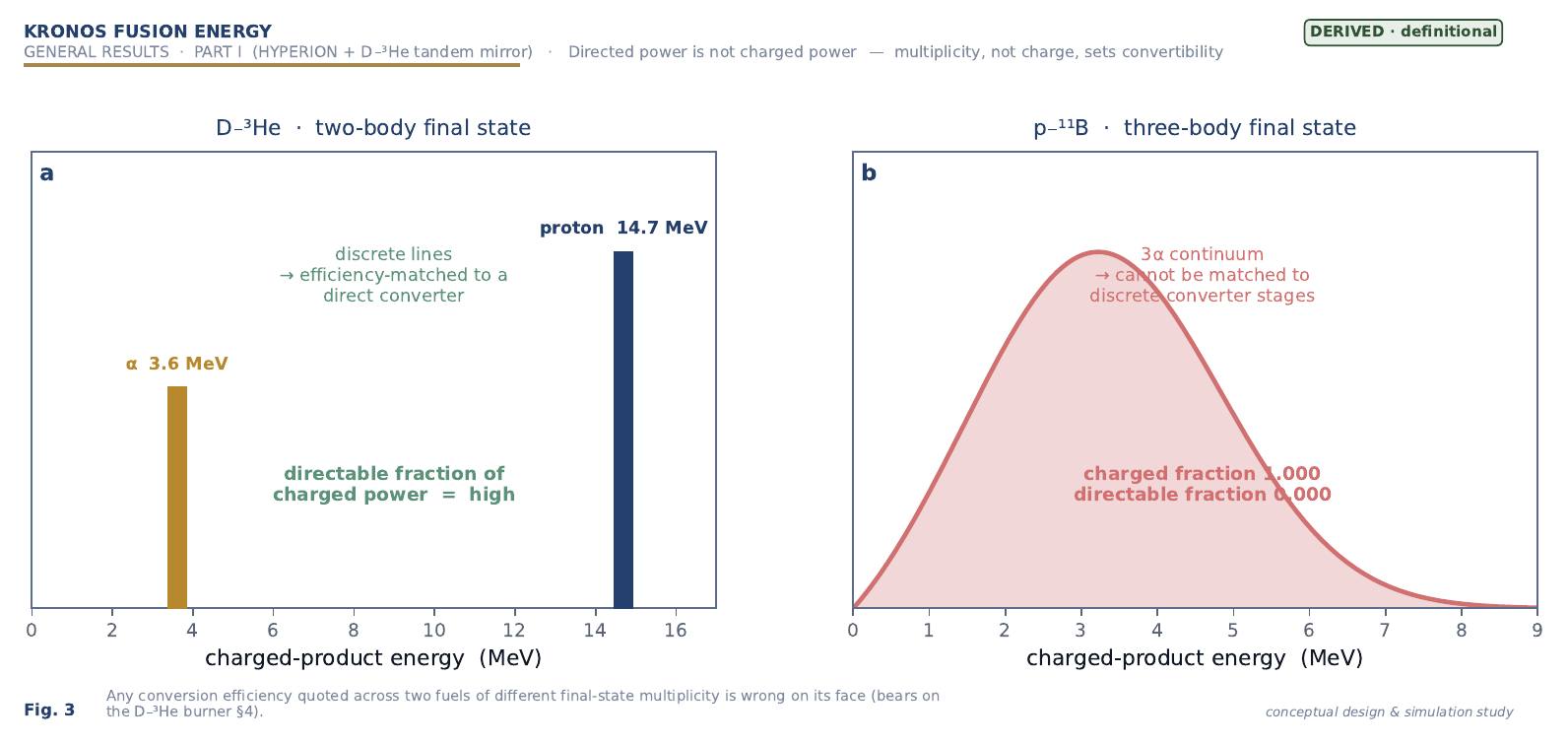}
\caption{Charged versus directable power fraction by fuel. The D--\textsuperscript{3}He proton and alpha are
two discrete lines (favourable for grid-stack conversion); a $^3$He--$^3$He continuum carries no
transferable efficiency.}
\label{fig:S3}
\end{figure}

The four general results of the companion breeder study~\cite{hyperion} --- the self-heating knife edge,
gain saturation under unbounded confinement, the affine effective-charge scaling, and the distinction
between charged and directable power --- apply here unchanged. The last is load-bearing for the
direct-conversion analysis and is summarised in Figure~\ref{fig:S3}: a charged fusion product is not thereby
directable, because a three-body final state yields a continuum rather than discrete lines.

\section{The device}
\begin{figure}[htbp]\centering
\includegraphics[width=0.96\linewidth]{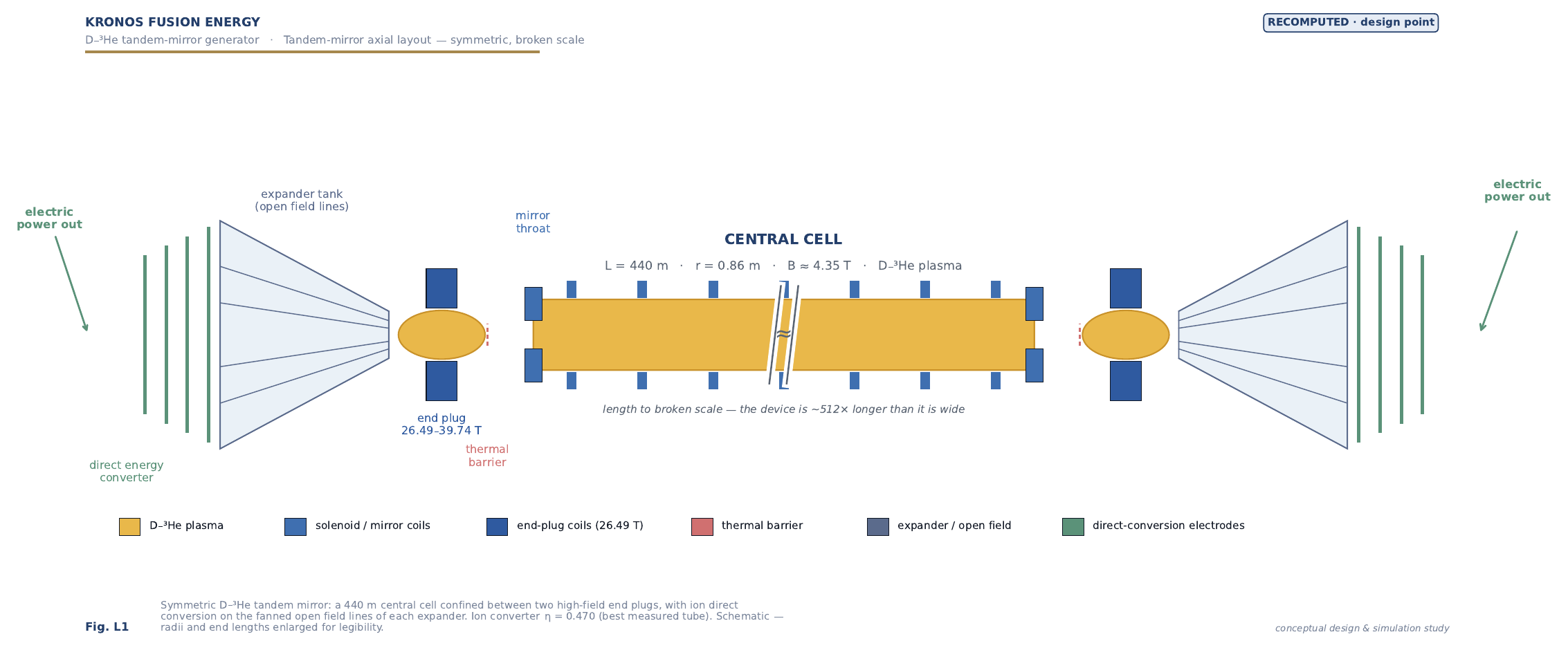}
\caption{Tandem-mirror axial layout: central cell, mirror throats, end plugs, and the direct-conversion end
tanks (conceptual design; no machine has been built).}
\label{fig:L1}
\end{figure}

\begin{figure}[htbp]\centering
\includegraphics[width=0.54\linewidth]{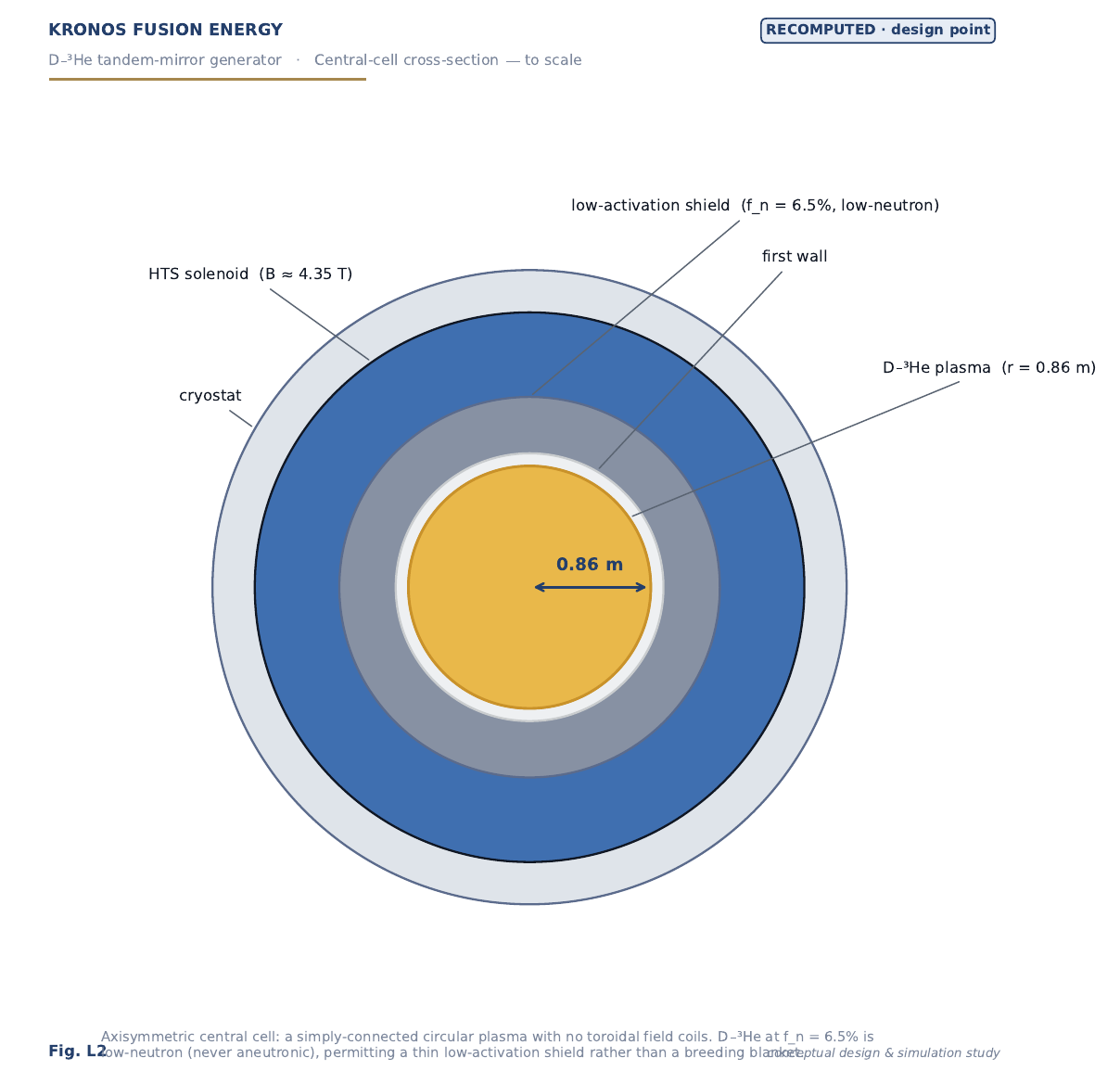}
\caption{Central-cell cross-section.}
\label{fig:L2}
\end{figure}

\begin{figure}[htbp]\centering
\includegraphics[width=0.82\linewidth]{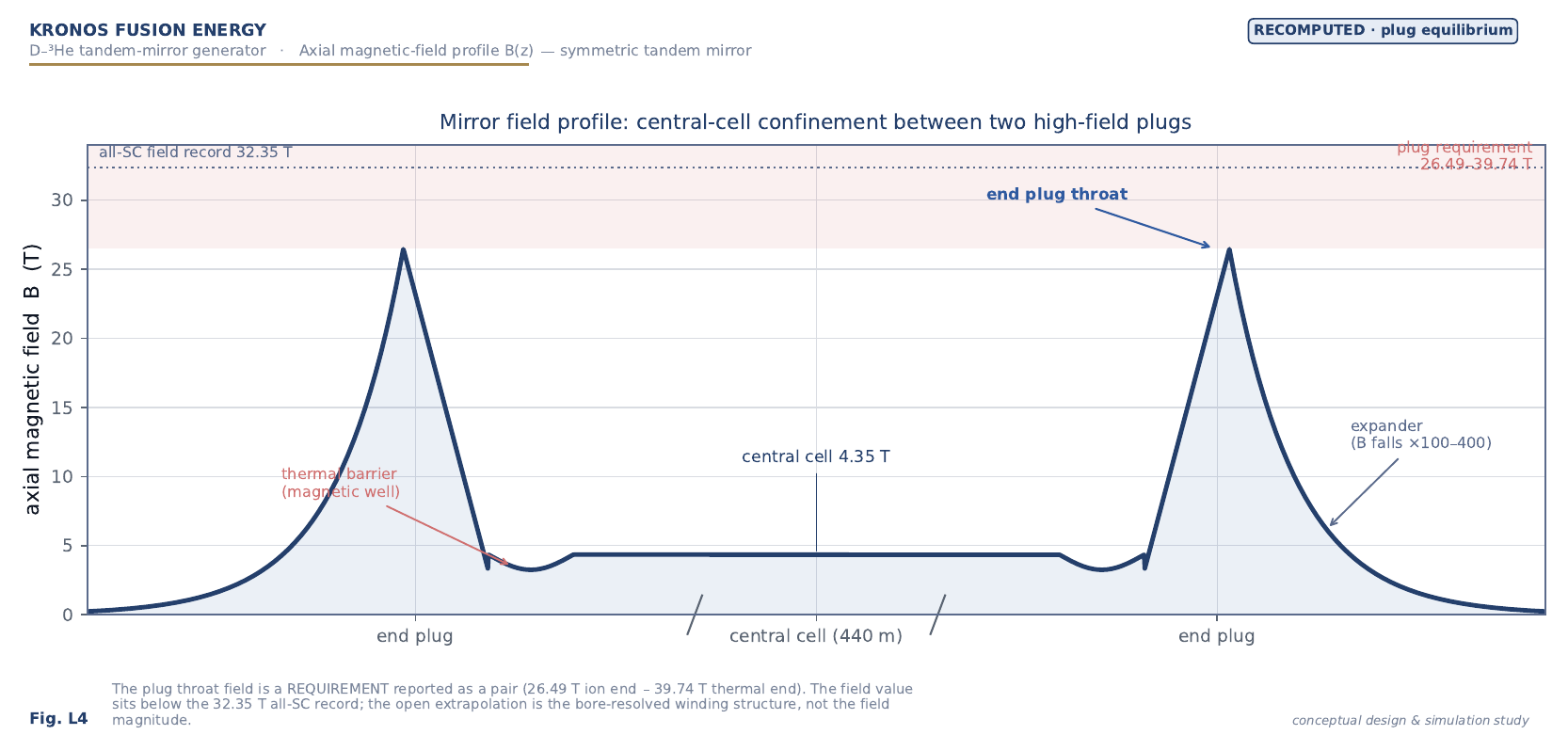}
\caption{Axial magnetic field profile: 4.35\,T central cell rising to the 26.49--39.74\,T plug throats, with
the expander fields at the ends feeding the converters.}
\label{fig:L4}
\end{figure}

The generator is an axisymmetric high-field tandem mirror with end plugs and direct energy conversion on the
open field lines. Figure~\ref{fig:L1} gives the axial layout, Figure~\ref{fig:L2} the central-cell
cross-section, and Figure~\ref{fig:L4} the axial field profile from the central cell through the mirror
throat to the plug.

\section{Exhaust: axial extraction, no divertor, no ELMs}
\label{sec:exhaust}
Because the field lines are open, exhaust leaves the machine \emph{axially} onto the direct-conversion
collectors. There is no X-point, no separatrix, no strike point, and no edge pedestal to destabilise, so
edge-localised modes (ELMs) do not exist as a phenomenon and no divertor is required --- an architectural
distinction from the tokamak breeder, not a mitigated version of the same problem. Triangularity is likewise
undefined: an open system has no closed flux surfaces, so it is not a parameter this machine possesses. The
counterpart requirement is the end-collector heat flux: 906.2\,MW through the two end apertures is
195\,MW\,m$^{-2}$ unexpanded; flux conservation with an end expander from the 26.49\,T ion-end throat to
$\sim$0.5\,T (a $\sim$53$\times$ area expansion) brings the collector loading to 3.7\,MW\,m$^{-2}$. No expander-field
specification exists in the record, so we state it as a requirement rather than a closure.

\section{Closure on measured component efficiencies}
\label{sec:closure}
\begin{figure}[htbp]\centering
\includegraphics[width=0.96\linewidth]{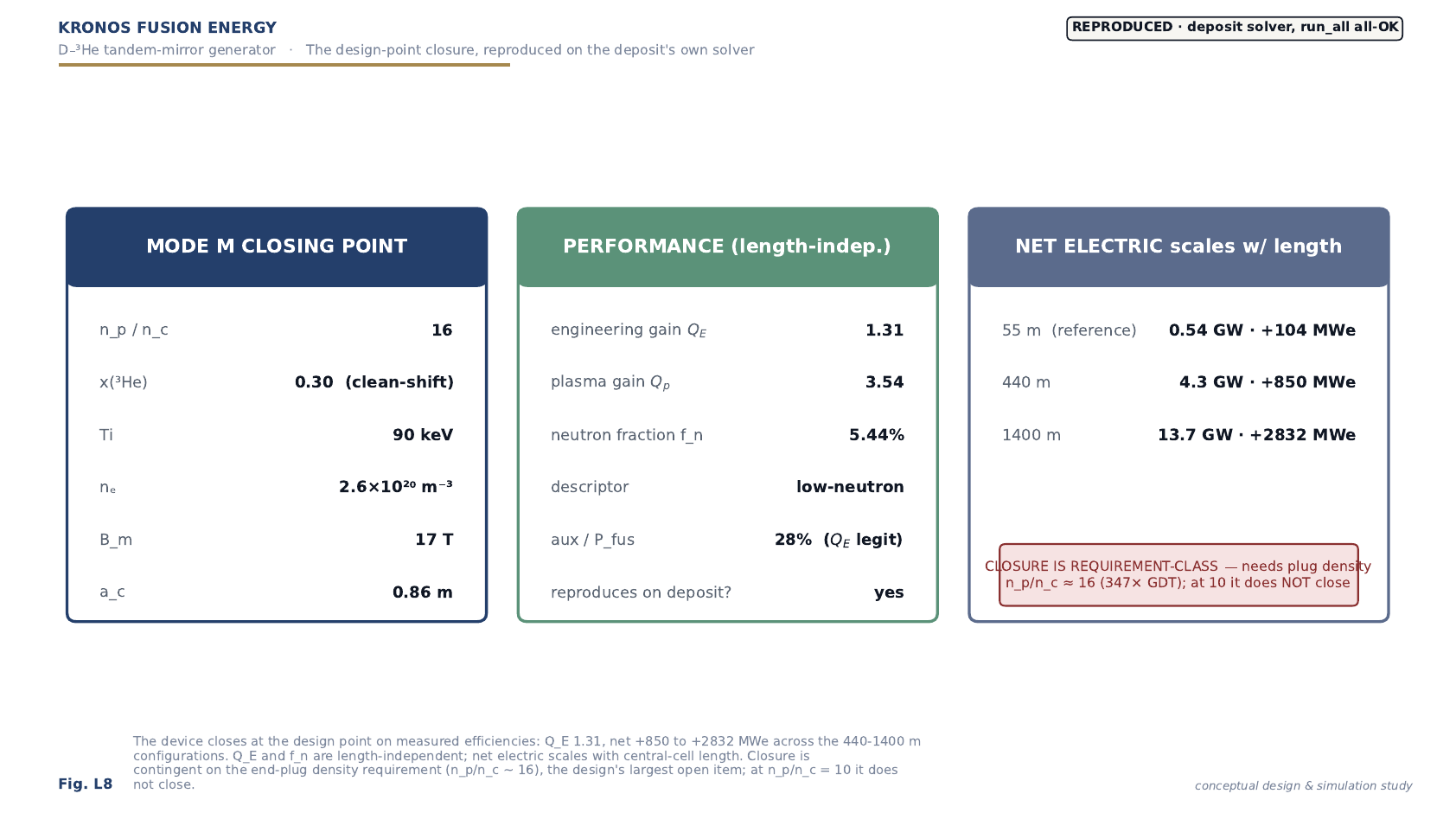}
\caption{The closure picture: the device closes at the design point ($x_{^3{\rm He}}=0.30$, $Q_E=1.31$,
net $+850$--$2832$\,MW$_{\mathrm{e}}$ at the required $n_p/n_c\approx16$), while pure deuterium fails
($Q_E=0.42$, net $-6197$\,MW$_{\mathrm{e}}$ at 440\,m) on the charged-power budget.}
\label{fig:L8}
\end{figure}

\begin{figure}[htbp]\centering
\includegraphics[width=0.9\linewidth]{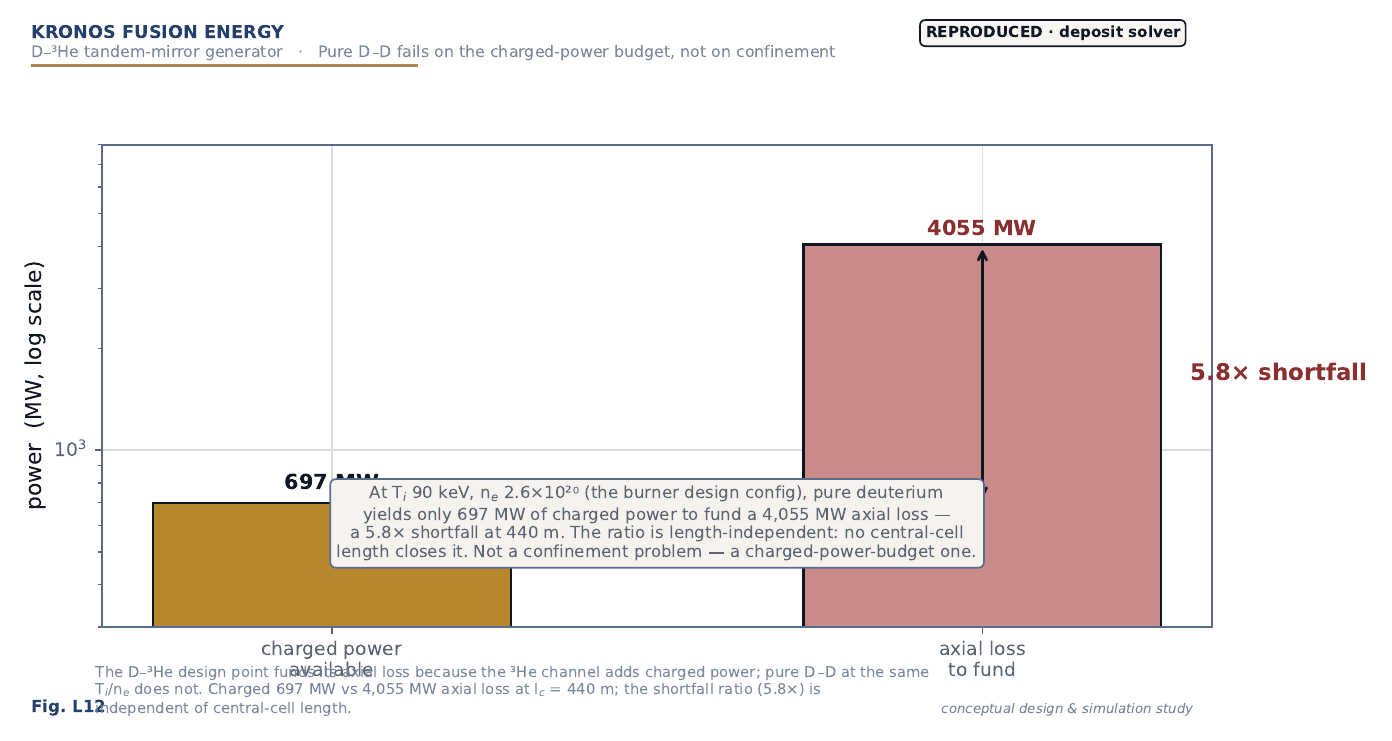}
\caption{Why pure deuterium does not close: at the design point ($T_e=90$\,keV) the charged power is a
factor $5.8$ short of the axial loss (697 versus 4055\,MW at 440\,m; the ratio is length-independent). The
mechanism is a charged-power budget, not confinement. Adding helium-3 lifts the charged fraction enough to close.}
\label{fig:L12}
\end{figure}

\begin{figure}[htbp]\centering
\includegraphics[width=0.82\linewidth]{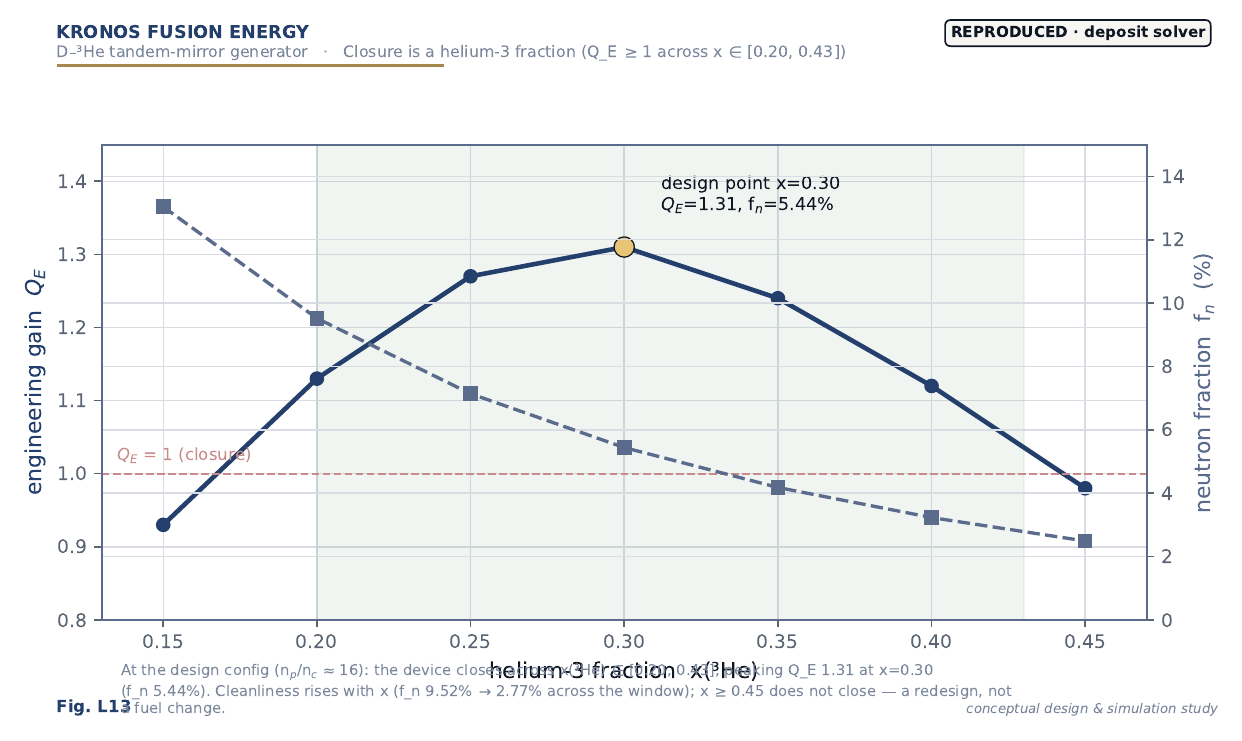}
\caption{Closure is a helium-3 fraction, not a date. At the design point $x_{^3{\rm He}}=0.30$ the gain
reaches $Q_E=1.31$ (at $n_p/n_c\approx16$); pure deuterium ($x=0$) fails at
$Q_E=0.42$. Closure spans $x_{^3{\rm He}}\in[0.20,0.43]$ with the neutron fraction falling $9.52\%\to2.77\%$.}
\label{fig:L13}
\end{figure}

The device closes with positive engineering gain on measured efficiencies at the design operating point
(Figure~\ref{fig:L8}) --- \emph{provided} the end plug reaches the required density ratio $n_p/n_c\approx16$.
\textbf{Closure} --- ions-only conversion at $\eta_{\mathrm{ion}}=0.470$, the best measured tube, with no
requirement-class \emph{efficiency} in the balance and no near-ignition flag --- is reached at
$x_{^3{\rm He}}=0.30$: $Q_E=1.31$ for a net $+850$ to $+2832$\,MW$_{\mathrm{e}}$ across the 440--1400\,m
configurations (Figure~\ref{fig:L13}); the net scales with central-cell length while $Q_E$ and
$f_n=5.44\%$ do not. \textbf{At the reference plug ratio $n_p/n_c=10$ the same balance does \emph{not}
close} ($Q_E=0.63$, net negative); the closing plug density ($\sim\!4\times10^{21}$\,m$^{-3}$, $\sim$two
orders of magnitude above any operated tandem-mirror plug) is the design's single largest open requirement,
specified rather than demonstrated. \textbf{Pure deuterium does not
close:} $Q_E$ falls to $0.42$ (net $-6.2$ to $-19.6$\,GW$_{\mathrm{e}}$ across the 440--1400\,m
configurations), and the mechanism is a charged-power budget, not confinement --- at the design operating
point ($T_e=90$\,keV) the charged power is a factor $5.8$ short of the axial loss (697 versus 4055\,MW at
440\,m; the ratio is length-independent, Figure~\ref{fig:L12}).

\begin{figure}[htbp]\centering
\includegraphics[width=0.78\linewidth]{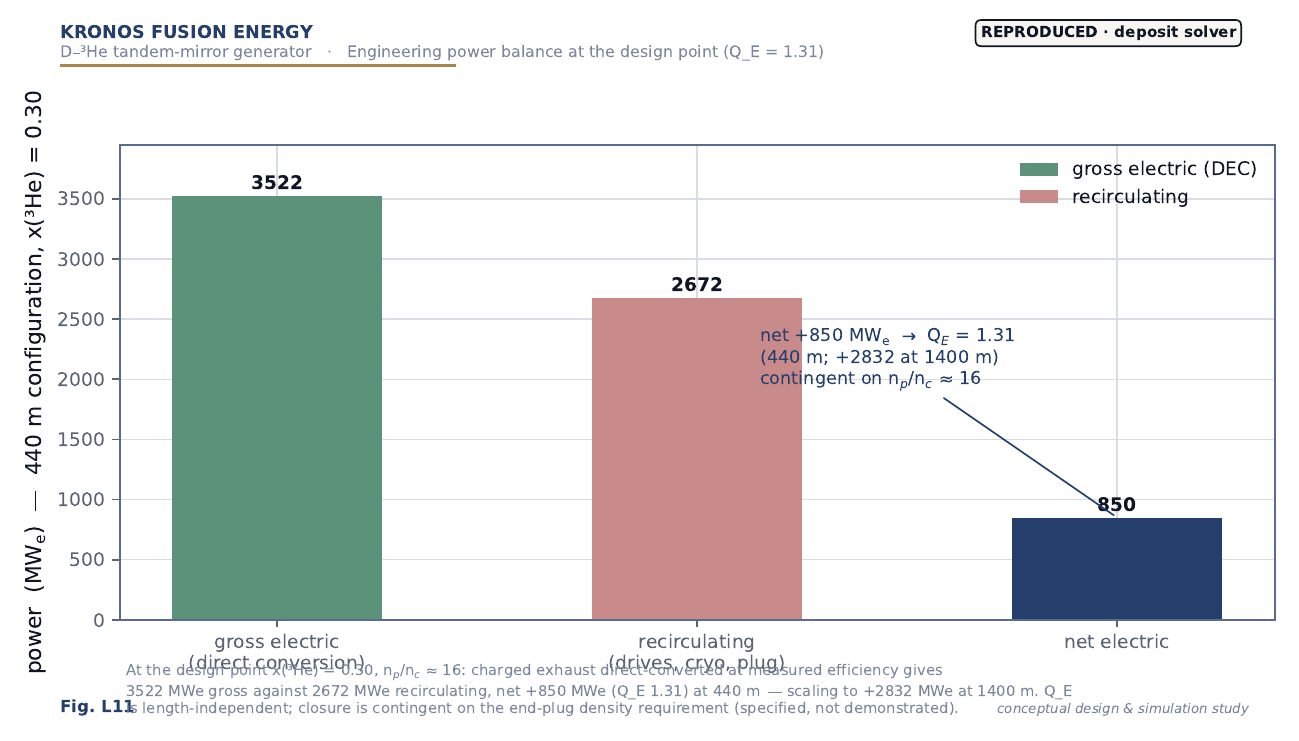}
\caption{Engineering power balance at the design point ($x_{^3{\rm He}}=0.30$, $n_p/n_c\approx16$): gross
direct-conversion electric exceeds the recirculating power to give $Q_E=1.31$ and a net
$+850$--$2832$\,MW$_{\mathrm{e}}$ across the 440--1400\,m configurations, on measured efficiencies --- no
requirement-class \emph{efficiency}; the plug density is the requirement.}
\label{fig:L11}
\end{figure}

\section{The novel result: synchrotron loss is not a fixed fraction of fusion power}
\label{sec:sync}
\begin{figure}[htbp]\centering
\includegraphics[width=0.82\linewidth]{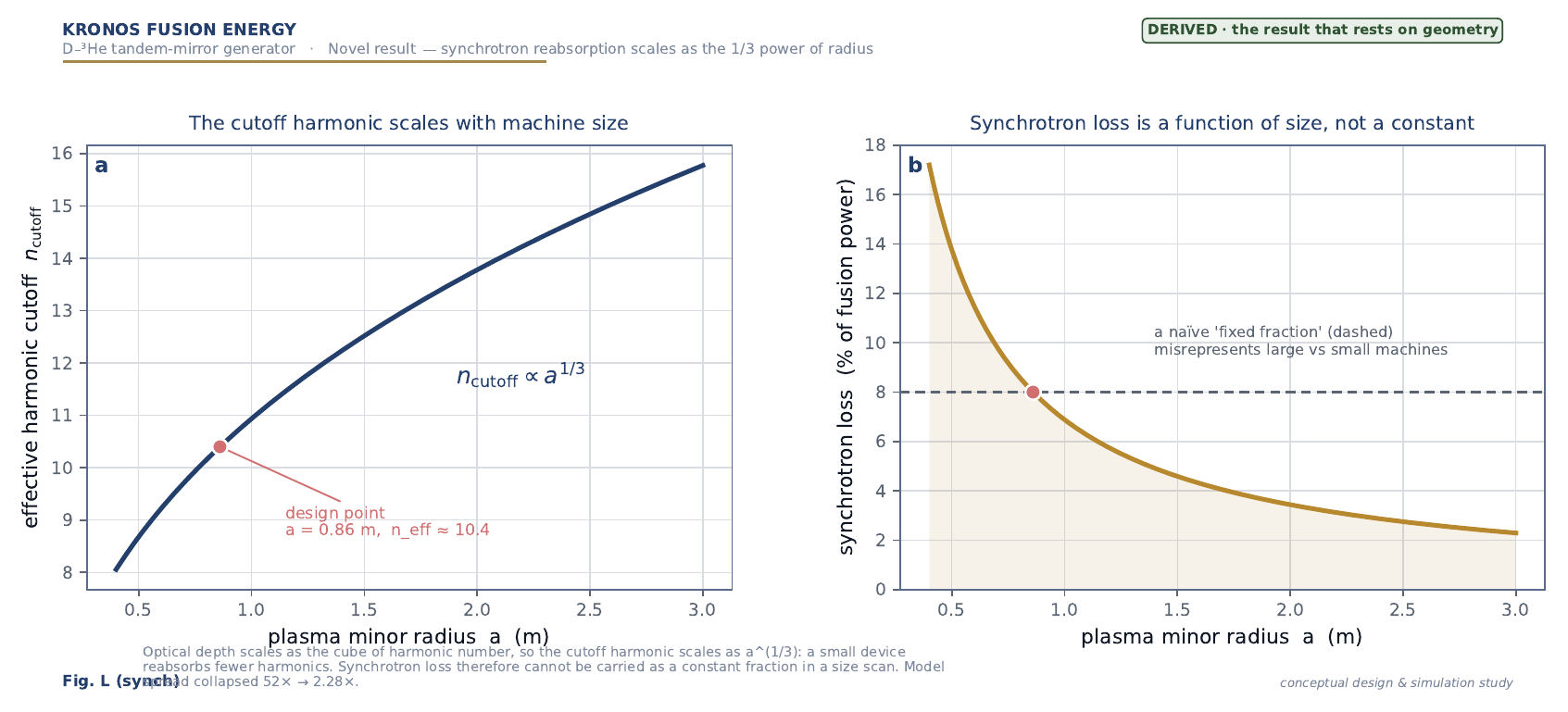}
\caption{The synchrotron effective harmonic cutoff versus plasma minor radius, $n^\ast\propto a^{1/3}$
(Eq.~\ref{eq:nstar}): synchrotron loss is a design lever, not a fixed fraction of fusion power.}
\label{fig:L5}
\end{figure}

In a magnetised plasma the cyclotron harmonics below a cutoff are reabsorbed and only harmonics above it
escape. The optical depth at harmonic $n$ falls steeply with $n$ (as $n^{-3}$ in the relevant limit), while
the escaping surface power at a given harmonic scales with the plasma surface-to-volume ratio, i.e.\ with
$1/a$. Setting the Rayleigh--Jeans surface ceiling equal to the optically-thin emission bound and solving
for the harmonic at which they cross gives an \emph{effective harmonic cutoff}
\begin{equation}
n^\ast \propto a^{1/3}\,n_e^{1/3}\,B^{-1/3},
\label{eq:nstar}
\end{equation}
with $n^\ast=24.75$ at $a=0.86$\,m, $n_e=10^{20}$\,m$^{-3}$, $T_e=100$\,keV, $B=5$\,T. Because the escaping
power depends on which harmonics clear the cutoff, and $n^\ast$ moves with the machine, \textbf{synchrotron
loss is a function of device size, not a fixed fraction of fusion power} (Figure~\ref{fig:L5}). A smaller
device reabsorbs fewer harmonics and radiates more, at the same density and field. The nearest prior
treatment~\cite{momota} models reabsorption as a $\beta$-dependent scalar and cannot reproduce this size
dependence; the closed forms of Albajar and of Trubnikov~\cite{km} give a loss but not a cutoff
parameterisation. Two qualifications travel with the result: it is a \emph{reparameterisation}, not a
measurement --- the synchrotron uncertainty is reduced to one experimentally addressable parameter, not
resolved --- and any threshold quoted against $n^\ast$ must state the engineering-gain convention.

\section{Direct energy conversion}
\label{sec:dec}
\begin{figure}[htbp]\centering
\includegraphics[width=0.96\linewidth]{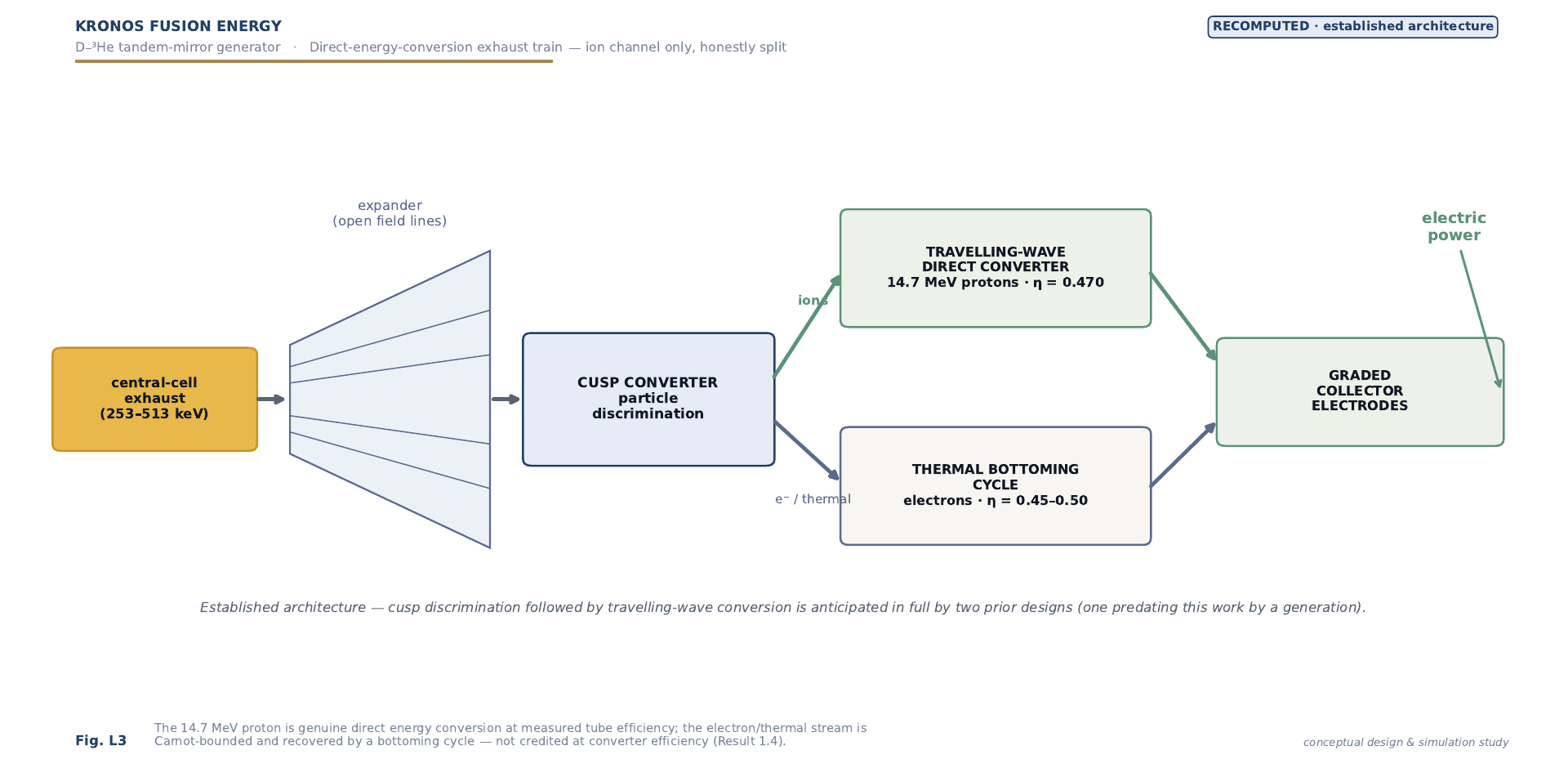}
\caption{The direct-conversion exhaust train (implementation of established architecture): cusp-type
particle discrimination, travelling-wave conversion of the high-energy protons, and electron/thermal
recovery by a bottoming cycle.}
\label{fig:L3}
\end{figure}

\begin{figure}[htbp]\centering
\includegraphics[width=0.82\linewidth]{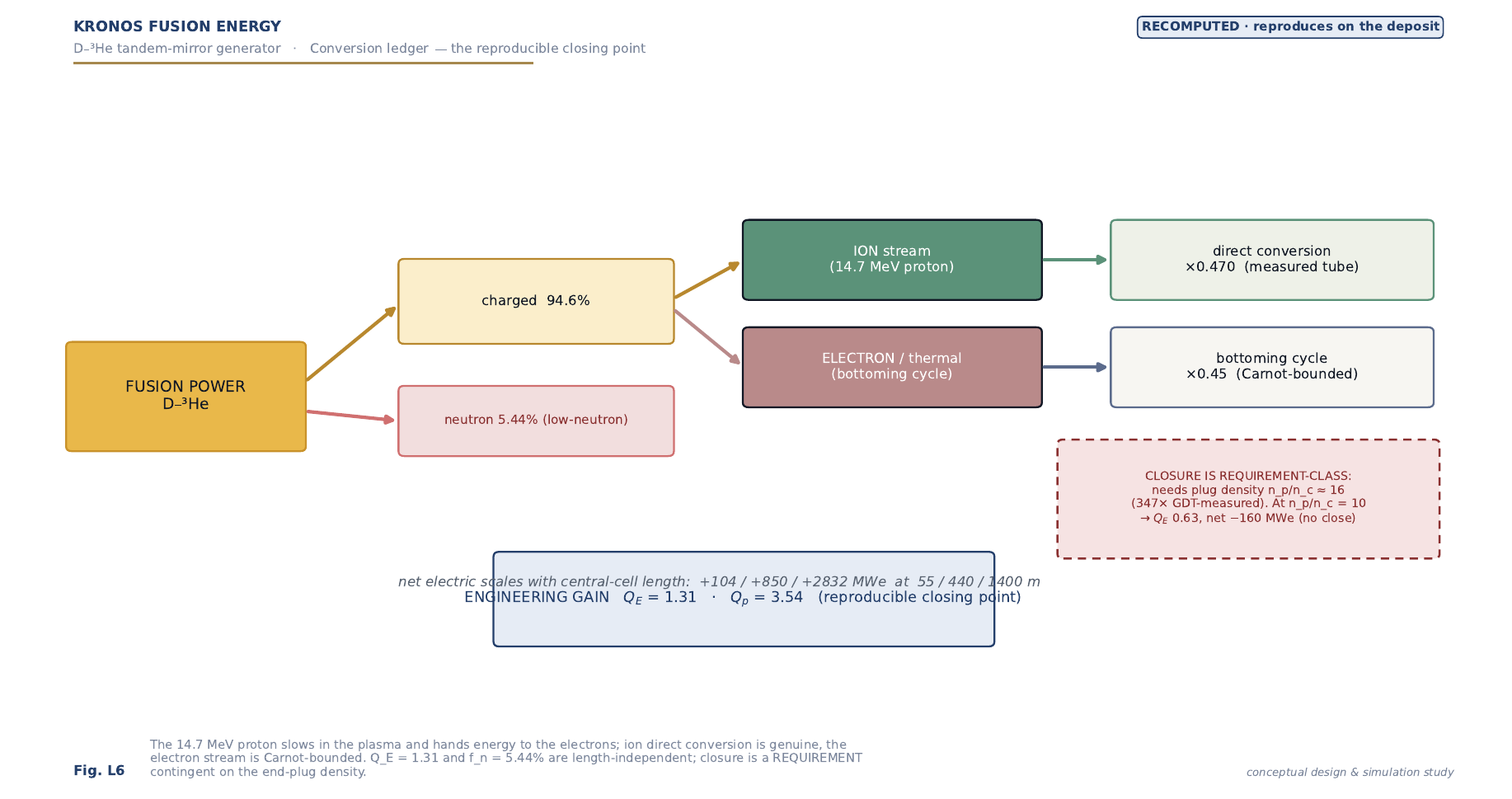}
\caption{Per-channel conversion power ledger (megawatts). The axial split favours the electron stream, so
splitting the channels honestly is expensive rather than free, and the resulting gain is a floor.}
\label{fig:L6}
\end{figure}

Direct conversion is applied to the ion stream only; the electron/thermal channel is recovered with a
bottoming cycle at 45--50\%, not at converter efficiency, because thermal energy converted to electricity is
Carnot-bounded (the charged-versus-directable result). Table~\ref{tab:dec} gives the per-stage efficiencies
adopted, each with its basis; Figures~\ref{fig:L3}--\ref{fig:L6} show the conversion train and its
per-channel power ledger. The exhaust train assumed here --- cusp-type conversion for particle
discrimination followed by travelling-wave conversion for high-energy protons --- is anticipated in full by
two prior designs~\cite{momota,takeno}, one predating this work by a generation; we present it as an
implementation of established architecture, not a contribution.

\begin{table}[htbp]\centering\footnotesize
{\setlength{\tabcolsep}{5pt}\begin{tabularx}{\textwidth}{@{}>{\raggedright\arraybackslash}Xccl@{}}
\br
channel / stage & adopted $\eta$ & band & basis \\
\mr
ion collector (Venetian-blind class) & 0.470 & 0.48--0.65 & best measured ion tube; flag: below the 0.60 two-stage optimum \\
electron/thermal $\to$ bottoming cycle & 0.45 & --- & documented default; not converter efficiency \\
thermionic topping on end-wall dump & 0.505 & 0.45--0.56 & Go \emph{et al.}\ (2017), $\eta_{\mathrm{TI}}=0.10$ (TOPAZ-class) \\
wall thermal + radiation, thermionic & 0.10 & 0.10--0.20 & TEC review; Carnot-consistent at 1000--1300\,K \\
D--$^3$He spectrum & \multicolumn{3}{l}{two discrete lines (p 14.66\,MeV, $\alpha$ 3.69\,MeV) --- favourable for grid-stack DEC} \\
$^3$He--$^3$He spectrum & \multicolumn{3}{l}{three-body continuum --- \textbf{no transferable efficiency}; requirement} \\
\br
\end{tabularx}}
\caption{Per-stage direct-conversion efficiencies. The ledger closes on the measured ion-tube value; the
electron channel is a bottoming cycle, and the two fuels are not interchangeable in efficiency.}
\label{tab:dec}
\end{table}

\begin{figure}[htbp]\centering
\includegraphics[width=0.80\linewidth]{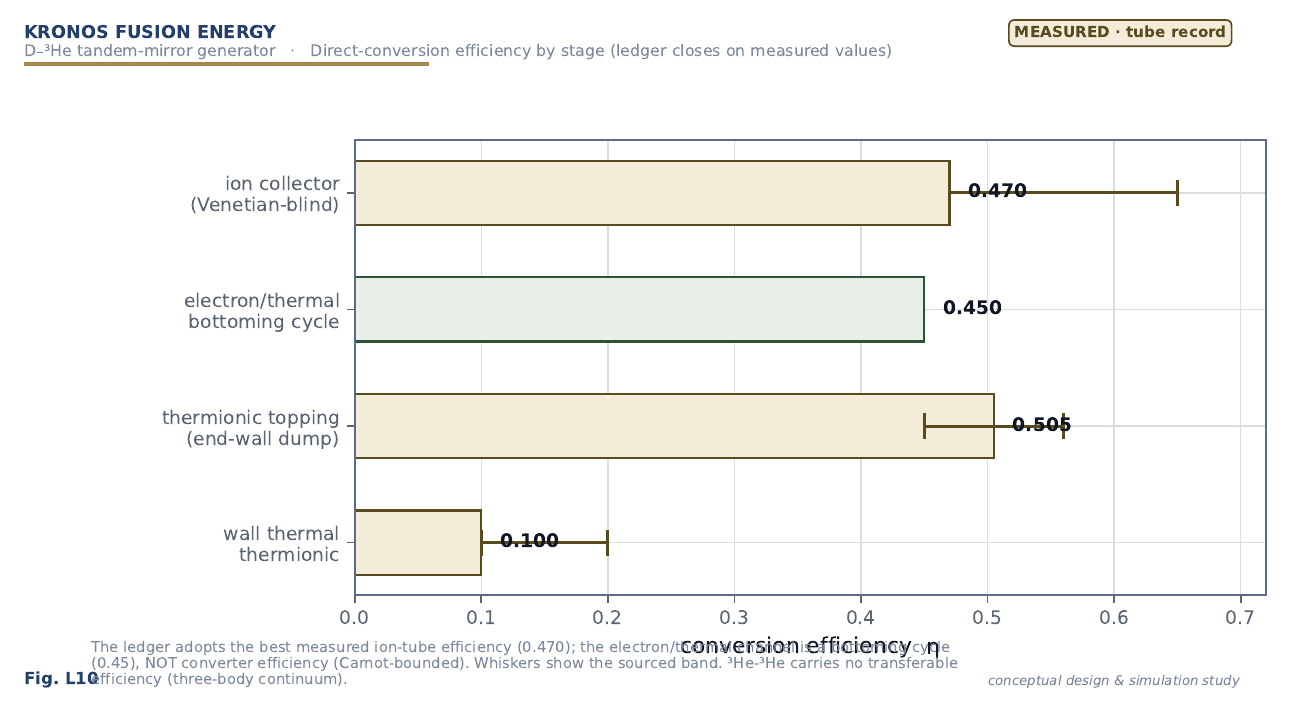}
\caption{Direct-conversion efficiency by stage. The ledger closes on the best measured ion-tube efficiency
(0.470); the electron/thermal channel is a bottoming cycle, not converter efficiency. Whiskers show the
sourced band.}
\label{fig:L10}
\end{figure}

\section{Extrapolations: two, not three, plus one real gate}
\label{sec:extrap}
\subsection{The plug field is not an extrapolation; the plug coil is the open structural gate}
\begin{figure}[htbp]\centering
\includegraphics[width=0.82\linewidth]{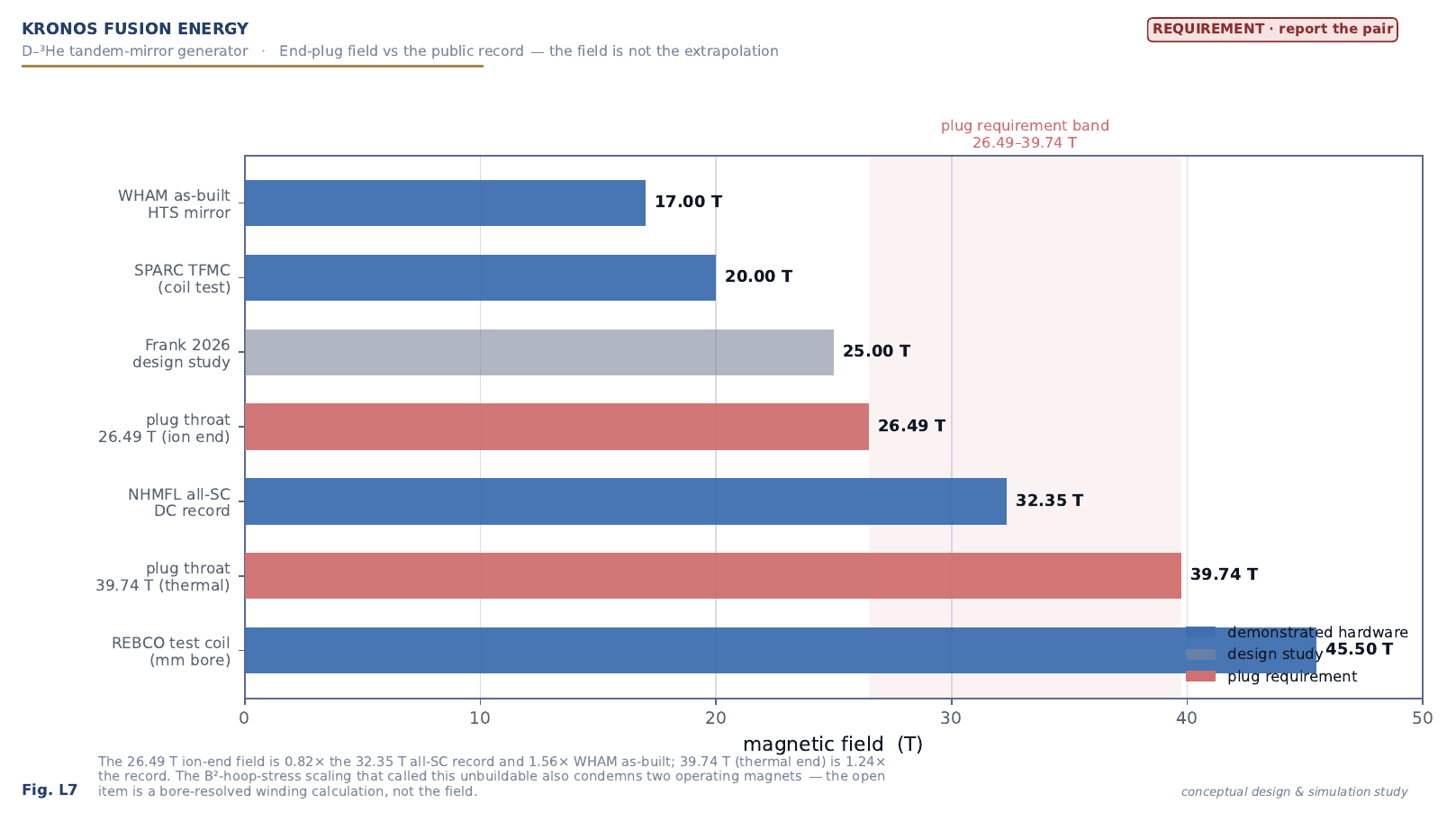}
\caption{The plug-field requirement (26.49--39.74\,T) against the public demonstrated record --- WHAM
(17\,T), the SPARC TF model coil (20\,T), and the 32.35\,T all-superconducting record: the field is
$0.82\times$ an existing magnet.}
\label{fig:L7}
\end{figure}

The plug throat field requirement is the pair 26.49--39.74\,T, which is $0.82\times$ an existing 32.35\,T
all-superconducting record (Figure~\ref{fig:L7}). The field value is below two existing REBCO magnets, so
the field is not the extrapolation. The pure magnetic pressure at 26.49\,T is 279\,MPa, and existing magnets
operate above that in small bores; the honest location of the extrapolation is therefore the small-bore
plug-coil \emph{integration} --- winding-pack geometry, current density, quench protection, and REBCO
neutron lifetime at the residual (low-neutron, not zero) plug flux. An earlier internal scaling that
classified the field as an extrapolation is withdrawn as a method defect: the scaling
$\sigma\propto(B/17)^2$ also declares the existing NHMFL 32\,T and 45\,T magnets unbuildable, because a
field-squared form cannot see bore radius, whereas the hoop stress from the $J_\theta\times B_z$ body force
scales as $J_\theta B_z r$ (azimuthal current density, axial field, bore radius) and a small bore is the
favourable direction --- yet even there, a structural analysis at the sourced design bore ($a_1=0.648$\,m)
finds the plug coil \emph{infeasible}: peak hoop stress 2916--4253\,MPa (2.7--3.9$\times$ the reinforced
allowable) at 4.6--6.5$\times$ the REBCO strain cap, so the plug winding is carried as a requirement-class
gate needing a strain-first architecture or a revised geometry, not an engineering refinement.

\subsection{Electron direct conversion is a requirement; the thermal barrier is the one real gate}
\begin{figure}[htbp]\centering
\includegraphics[width=0.96\linewidth]{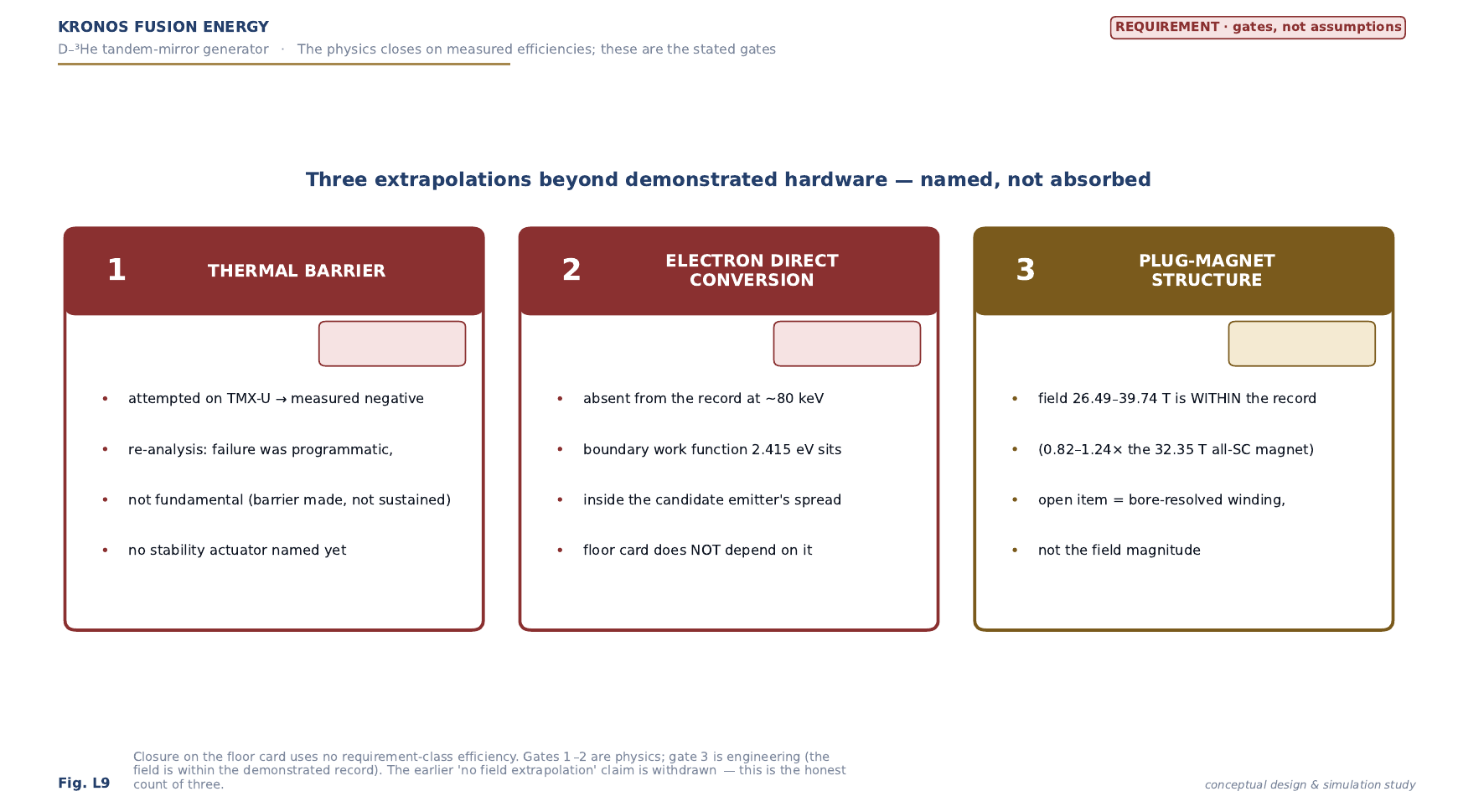}
\caption{The named extrapolations and the one real physics gate (the thermal barrier), carried openly with
their evidence class rather than absorbed into a single optimum.}
\label{fig:L9}
\end{figure}

Electron direct conversion at the relevant energy appears nowhere in the retrieved experimental record and
is stated as a requirement; the ion-only closure does not use the electron channel. The thermal barrier was
attempted on a historical tandem mirror and returned a measured negative; re-analysis attributes the failure
to programmatic rather than fundamental causes, but a measured negative is a measured negative, and no
stability actuator is named for this configuration. Figure~\ref{fig:L9} summarises the named extrapolations
and the gate.

\section{Comparison with prior mirror and D--$^3$He designs}
\begin{table}[htbp]\centering\footnotesize
{\setlength{\tabcolsep}{4pt}\begin{tabularx}{\textwidth}{@{}l>{\raggedright\arraybackslash}X>{\raggedright\arraybackslash}X@{}}
\br
axis & prior designs~\cite{ra,momota,wham} & this work \\
\mr
converter efficiency basis & aspirational ($\sim$70--80\% projected) & measured ion-tube (0.470), flagged \\
synchrotron treatment & fixed fraction / $\beta$-scalar & size-dependent cutoff $n^\ast\propto a^{1/3}$ \\
plug field & --- (WHAM as-built 17\,T) & 26.49\,T, stated as $0.82\times$ an existing record \\
extrapolations & often absorbed & two named + one physics gate, with a fail branch \\
\br
\end{tabularx}}
\caption{The mirror concept and the converter architecture are prior art; what is distinctive is closing on
measured efficiencies, the size-dependent synchrotron result, and the explicit gate accounting.}
\label{tab:cmp}
\end{table}

\section{Discussion}
The generator's physics stands on its own and is deliberately reported without economics: its near-term
value is a physics result and a technology base --- high-field magnets and direct conversion. Any commercial
analysis is confined to a separate companion. The honest posture is that closure rests on measured
efficiencies with one recovered deficit
stated as a requirement, that synchrotron loss is now a design lever rather than a fixed uncertainty, and
that of the three historical extrapolations only the thermal barrier remains a genuine physics gate. That is
a materially stronger and more truthful position than a single blended optimum, and it is why the generator
paper is separated from, and not contingent on, the breeder economics.

\section{Limitations}
The thermal barrier is the one physics gate, with a measured historical negative and no named stability
actuator. Electron direct conversion is a requirement. The assumed capacity factor is unsupported (no
component-lifetime basis) and is used in no physics claim here. The engineering gain
($Q_E=1.31$ at the design point) is computed on measured efficiencies but is \emph{contingent on the end-plug
density requirement} $n_p/n_c\approx16$ (specified, not demonstrated --- the largest open item); at the
reference plug ratio the balance does not close. The
pure-D--D non-closure is a charged-power-budget result, structural across $T_e$ 90--400\,keV. $^3$He--$^3$He
carries no transferable conversion efficiency from D--$^3$He. The wall reflectivity that the synchrotron
budget requires has no measurement at the relevant frequencies; the margin, not the optical constants,
carries the conclusion.

\section{Conclusion}
A deuterium--helium-3 tandem-mirror generator closes with positive engineering gain on \emph{measured}
component efficiencies at the design operating point ($x_{^3{\rm He}}=0.30$): $Q_E=1.31$, for a net electric
output of $+850$ to $+2832$\,MW$_{\mathrm{e}}$ across the 440--1400\,m configurations, with no
requirement-class \emph{efficiency} in the balance. That closure is contingent on a single named requirement
--- an end-plug density ratio $n_p/n_c\approx16$, specified but not demonstrated and the design's largest
open item; at the reference plug ratio the balance does not close ($Q_E=0.63$), and pure deuterium does not
close at any plug ratio ($Q_E=0.42$), for a charged-power-budget reason rather than a confinement one. The
study's principal new result is that synchrotron reabsorption is size-dependent --- the effective harmonic
cutoff scales as $n^\ast\propto a^{1/3}$ --- so synchrotron loss is a design lever rather than a fixed
fraction of fusion power. Of the three historical extrapolations, the plug \emph{field} is retired
($0.82\times$ an existing all-superconducting record), leaving the plug \emph{density} ($n_p/n_c\approx16$)
and electron direct conversion as named requirements and the thermal barrier --- which returned a measured
negative on a historical tandem mirror --- as the one genuine physics gate. The physics stands on its own and
is reported without economics, which are treated separately and are not a condition of the result.

\section*{Acknowledgments}
\addcontentsline{toc}{section}{Acknowledgments}
The authors thank Dr Patrick H Diamond for critical review of the manuscript.

\section*{Data availability}
\addcontentsline{toc}{section}{Data availability}
Headline quantities are regenerable by named scripts that read their inputs from a declared-parameter
table. The simulation code and validation data (physics only) are archived at Zenodo,
\doi{10.5281/zenodo.21746479}; any economic analysis is reported separately and is not included in the
public deposit.
This paper is part of a five-paper Kronos 2026 design series whose full simulation-and-data record
spans five companion Zenodo deposits: the spherical-tokamak breeder \doi{10.5281/zenodo.21746157}, this
burner deposit, the REBCO magnet and tape system \doi{10.5281/zenodo.21842514} (whose bore-resolved
structural analysis is the source of the plug-coil gate of
section~\ref{sec:extrap}), direct energy conversion \doi{10.5281/zenodo.21842864}, and AI/quantum
control \doi{10.5281/zenodo.21842371}.
The deposited reduced-order physics engines for this machine and the companion breeder can additionally be
run live in the browser, with no installation, at \url{https://www.kronosfusionenergy.com/physics_Validation_Simulation}.

\section*{Competing interests}
\addcontentsline{toc}{section}{Competing interests}
Provisional patent applications relating to aspects of this work have been filed.

\end{document}